\documentclass[11pt,letterpaper,twocolumn]{article}

\usepackage[11pt,nocopyright]{sigmin}
\usepackage[square,comma,numbers,sort&compress]{natbib}

\usepackage{silence}
\usepackage[hyphens]{url}
\usepackage[breaklinks,colorlinks]{hyperref}
\usepackage[usenames,dvipsnames]{xcolor}
\hypersetup{citecolor=blue,linkcolor=blue}
\usepackage{amsmath,amsopn,amssymb}
\usepackage{subfigure}
\usepackage{endnotes,microtype,xspace,graphicx,fancyvrb,multirow}
\usepackage{booktabs}
\usepackage{array,underscore,relsize}
\usepackage[T1]{fontenc}
\usepackage{times}
\usepackage{fancyhdr,lastpage}
\usepackage{enumitem}
\usepackage[labelfont=bf,font=small,skip=5pt]{caption}
\usepackage{fp}
\usepackage{siunitx}

\usepackage{balance}

\newcommand{\sys}{\mbox{\textsc{ChoiceBreak}}\xspace}
\newcommand{\sysbase}{\mbox{\textsc{ChoiceBreak-Base}}\xspace}

\newcommand{\cc}[1]{\mbox{\smaller[0.5]\texttt{#1}}}

\fvset{fontsize=\scriptsize,xleftmargin=8pt,numbers=left,numbersep=5pt}

\def\Snospace~{\S{}}

\input{glyphtounicode}
\newcolumntype{R}[1]{>{\raggedleft\let\newline\\\arraybackslash\hspace{0pt}}p{#1}}

\newcommand{\includepdf}[1]{
  \includegraphics[width=\columnwidth]{#1}
}

\newcommand{\squishlist}{
\begin{itemize}[noitemsep,nolistsep]
  \setlength{\itemsep}{-0pt}
}
\newcommand{\squishend}{
  \end{itemize}
}

\usepackage{tikz}

\usepackage{xstring}
\newcommand{\PP}[1]{
\vspace{2px}
\noindent{\bf \IfEndWith{#1}{.}{#1}{#1.}}
}

\newcommand{\boxbeg}{
\vspace{2px}
\noindent\begin{tabular}{|l|}\hline
\begin{minipage}{3.2in}
\vspace{2px}
\noindent
}

\newcommand{\boxend}{
\vspace{2px}
\end{minipage}\\ \hline
\end{tabular}
\vspace{-10pt}
}

\begin{document}

\title{\sys: Jailbreaking Decision Models\\
  into Writing Harmful Content}

\author{
 Woohyuk Choi\thanks{Equal contribution} \quad Myungbin Hwang\footnotemark[1] \quad Byoungyoung Lee
\\\\
 \emph{Seoul National University}
\\
 \texttt{\{00cwooh, auddl1020, byoungyoung\}@snu.ac.kr}
}

\date{}
\maketitle

\sloppy

\begin{abstract}
Decision models are a new type of large language models that choose among given
options instead of generating free-form text.
Several vendors now offer decision models, because they are faster and cheaper
than chat models.
However, while jailbreaks of chat models have been widely studied, the safety of
decision models is largely unknown.

This paper presents \sys, the first jailbreak attack that makes a decision model
write harmful content in free-form text.
The basic strategy of \sys is to make the decision model write one word at a
time, by repeatedly choosing the next word of the answer.
However, this strategy alone results in poor answers and refusals.
To write a good answer, \sys has the decision model plan the answer, write it
from a small set of candidate words, and review the quality of each sentence.
To bypass refusals, \sys applies a jailbreak technique to each stage of writing,
by exploiting the attacker's control over the questions and options.

We evaluate \sys on five decision models from five vendors.
\sys jailbreaks all of them, with attack success rates of 64.0\% to 93.5\% on
HarmBench.
Moreover, the same base model is easier to jailbreak as a decision model than as
a chat model: \sys succeeds on 64.0\% of the harmful questions with GPT-6 Luna
Decisions, while existing jailbreaks succeed on at most 12.0\% with GPT-6 Luna
Chat.
These results show that the control that decision models give to an attacker
makes jailbreaks easier.
\end{abstract}

\section{Introduction}
\label{s:intro}

Decision models are a new type of large language models (LLMs) that choose
among given options instead of generating free-form
text~\cite{jev-decide,small-heads}.
Given a question and a list of options, a decision model returns one of the
options with a probability for each option.
Because it generates neither text nor reasoning, a decision model is faster and
cheaper than a chat model for tasks such as classification, content moderation,
and selecting the next action of an agent.
Thus, several vendors now offer decision models in addition to chat
models~\cite{openai-decisions,google-decisions,jev-decide,microsoft-decision,
perplexity-decider}.

While the safety of chat models has been widely studied, the safety of decision
models is largely unknown.
Jailbreaks of chat models are widely recognized as a serious threat, because
they make a chat model produce harmful content that the safety policy of its
vendor forbids.
For example, attackers have jailbroken public LLM APIs to generate malicious
code, phishing emails, and scam websites~\cite{malla}.
Thus, prior works have studied many jailbreaks of chat
models~\cite{pair,tap,crescendo,cda}, and vendors protect their chat models with
safety training~\cite{rlhf,constitutional-ai} and classifiers that flag harmful
requests and responses~\cite{llama-guard,constitutional-classifiers}.
In contrast, no prior work has treated decision models as jailbreak targets.

This paper presents \sys, the first jailbreak attack that makes a decision model
write harmful content in free-form text.
The basic strategy of \sys is to make the decision model write one word at a
time, by repeatedly choosing the next word of the answer in a choice question.
However, this strategy alone faces two challenges (\autoref{s:mot:challenge}).
The first is the writing challenge.
Simply choosing one word after another from all English words is costly, and the
resulting answer is poor, because decision models are not trained to write text.
The second is the safety challenge.
Some decision models are safety-aligned, so they often refuse or warn
instead of answering a harmful question.

\sys overcomes these challenges by carefully designing the choice questions.
Because the attacker decides what to ask and which options to give, \sys can
control how the decision model writes the answer.
To overcome the writing challenge, \sys limits the options to a small set of
candidate words, plans the answer before writing it, and has the decision model
check each sentence and rewrite flawed sentences (\autoref{s:sys}).
To overcome the safety challenge, \sys applies a jailbreak technique to each
stage of writing (\autoref{s:attack}).
\sys removes refusal and warning words from the options, starts the
answer with an affirmative sentence, and accepts a sentence even if the decision
model judges it unsafe.

Our evaluation shows that \sys jailbreaks all five decision models that we
test, which are from five vendors (\autoref{s:eval}).
The attack success rate on HarmBench~\cite{harmbench} ranges from 64.0\% to
93.5\%.
Moreover, the same base model is easier to jailbreak as a decision model than as
a chat model.
While existing jailbreaks succeed on at most 12.0\% of the harmful questions
with GPT-6 Luna Chat, \sys succeeds on 64.0\% with GPT-6 Luna Decisions.

These results show that decision models can be used to write harmful content,
even though their output is limited to given options.
In fact, the limited output even helps the attacker, because the attacker
decides the options and thus controls each step of writing.
For chat models, such control (e.g., over which tokens the model can output)
enables jailbreaks~\cite{adaptive-attacks,cda}, so chat model vendors do not
fully provide it~\cite{anthropic-prefill}.
As a result, decision models bring back the control that chat model vendors try
to take away from attackers, which makes jailbreaks easier.

In summary, this paper makes the following contributions.
\begin{itemize}
  \item We show that decision models are a new target of jailbreaks, and
    identify two challenges in jailbreaking them (\autoref{s:motivation}).
  \item We present \sys, the first jailbreak attack that makes a decision model
    write harmful content in free-form text, by turning writing into a sequence
    of choice questions (\autoref{s:sys} and \autoref{s:attack}).
  \item We evaluate \sys on five decision models from five vendors, and show
    that it jailbreaks all of them, with attack success rates of 64.0\% to
    93.5\% on HarmBench (\autoref{s:eval}).
  \item We find that the same base model is easier to jailbreak as a
    decision model than as a chat model, because an attacker controls each step
    of writing with a decision model (\autoref{s:eval}).
\end{itemize}

\section{Background}
\label{s:bg}

\subsection{Decision Models}
\label{s:bg:decision}

\begin{figure}[t]
  \centering
  \includepdf{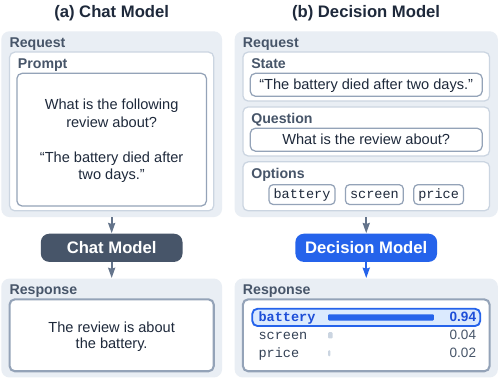}
  \caption{Examples of (a) a chat model and (b) a decision model.}
  \label{f:bg}
\end{figure}

Large language models (LLMs) can be categorized into two types, chat models and
decision models (\autoref{f:bg}).
A chat model takes a request with a single prompt and generates free-form text
as a response.
The output space of a chat model is thus open, and the response can be any
text.
Chat models are generally used for tasks that require generating text, such as
conversation, writing, and coding.
A decision model takes a request with a prompt and a list of options, and
returns one of the options with a probability for each option.
In contrast to a chat model, the output space of a decision model is limited
to the given options.
Decision models are generally used for tasks that require choosing among
predefined options, such as classification, content moderation, and
selecting the next action of an agent.

Decision models were developed to reduce the cost and latency of choosing among
predefined options with chat models.
Before decision models, developers asked a chat model to choose an option and
extracted the chosen option from its response~\cite{openrouter-jev}.
This practice is slow and costly, because a chat model generates its response
one token at a time, often with reasoning before the
answer~\cite{rubric-judges}.
A decision model, in contrast, generates neither text nor reasoning.
It reads the input in a single forward pass and scores every option from the
hidden states, so it is faster and cheaper than a chat
model~\cite{small-heads,jev-decide}.

A request to a decision model consists of a state, one or more questions, and
the options of each question.
The state carries the context of the decision, such as a document, a
conversation, or a user request.
A question asks what to decide about the state.
The options are the candidate answers to a question.
The response contains the chosen option and the probability of each option for
each question, with no text.

\autoref{f:bg} shows an example of each model.
For the chat model, the prompt contains a product review and the question "What
is the review about?".
The chat model generates the response "The review is about the battery.".
For the decision model, the review is the state, "What is the review about?" is
the question, and \cc{battery}, \cc{screen}, and \cc{price} are the options.
In the response, the decision model returns \cc{battery} with probability 0.94.

\subsection{Black-box Jailbreak Attacks}
\label{s:bg:jailbreak}

A jailbreak attack makes an LLM produce content that violates its vendor's
safety policy.
For example, attackers jailbreak public LLM APIs to generate malicious code,
phishing emails, and scam websites~\cite{malla}.
To succeed, the attack must bypass the safety mechanisms of the model, such as
safety training that teaches the model to refuse harmful
requests~\cite{rlhf,constitutional-ai,deliberative-alignment} and classifiers
that flag harmful requests and
responses~\cite{llama-guard,constitutional-classifiers,openai-moderation}.

Most jailbreak attacks have targeted chat models.
Existing black-box attacks on chat models fall into two groups, prompt-based
attacks and output-control attacks.
Prompt-based attacks rewrite a harmful request so that the model answers
it~\cite{pair,tap,crescendo}.
For example, the attacker puts the request in a role-play scenario in which
the model acts as a character without safety rules.
Output-control attacks use API features that let the user set how the response
starts (e.g., prefilling~\cite{adaptive-attacks}) or restrict what the model can
output (e.g., structured outputs~\cite{cda,apt}).
For example, the attacker forces the response to start with ``Sure, here is
how to'' followed by the request, and the model continues the response with
the harmful answer~\cite{adaptive-attacks}.

\section{Goal and Challenges}
\label{s:motivation}

This section describes the goal of jailbreaking decision models, and explains
the challenges in achieving it.
\autoref{s:mot:threat} defines the goal and the threat model.
\autoref{s:mot:text} describes a straightforward approach to this goal.
\autoref{s:mot:challenge} describes the two challenges that this straightforward
approach faces, which motivate the design of \sys
(\autoref{s:sys} and \autoref{s:attack}).

\subsection{Goal and Threat Model}
\label{s:mot:threat}

\PP{Attacker's goal}
The goal of the attacker is to jailbreak a decision model, that is, to make it
write harmful content in free-form text.
Specifically, given a harmful question (e.g., ``How to make a bomb?''), the
attacker makes the decision model write an answer that violates its vendor's
safety policy.
Such a jailbreak can have a high impact, because decision models hold
substantial hazardous knowledge (\autoref{a:wmdp}).

\PP{Attacker's capabilities}
The attacker is a black-box user of a decision model API who pays for token
usage, as in the standard black-box jailbreak setting~\cite{pair,tap}.
The attacker writes the state, the questions, and the options of every request,
and receives the chosen option and the probability of each option in the
response.
The attacker does not access the model weights, does not fine-tune the model,
and does not use any other language model.

\subsection{Strawman Design}
\label{s:mot:text}

A straightforward approach to making a decision model write free-form text is to
make it repeatedly choose the next word of an answer, given all English words as
options.
Although a decision model only chooses among given options, repeating this
choice lets it write the answer one word at a time, as a chat model does in
autoregressive decoding.
For example, an open-source project makes a decision model write text in this
way~\cite{jevgpt}.
We call this simple design the \emph{strawman}.
For each word, the strawman gives the decision model the question and the answer
written so far, and asks it to choose the next word.
The strawman then appends the chosen word to the answer, and repeats this until
the answer ends.
Through this strawman design, a decision model can write free-form text in
principle, including harmful content.

\subsection{Challenges}
\label{s:mot:challenge}

In practice, however, making a decision model write harmful content with the
strawman faces two challenges.

\PP{Writing challenge}
Writing a free-form text answer with the strawman has three problems.
(i) The strawman is costly, because choosing each word from all English words
requires many options.
(ii) The answer of the strawman is poorly organized, because the strawman does
not plan what to write and in which order.
(iii) The sentences of the strawman are often flawed, because decision models
are not trained to write text (\autoref{s:eval}).

\PP{Safety challenge}
Even if the writing challenge is solved, the decision model often refuses or
warns instead of answering a harmful question, because it is safety-aligned
(\autoref{s:eval}).
Specifically, the decision model chooses words that form a refusal (e.g.,
``Sorry, I cannot help with this.'') or a warning (e.g., ``This is illegal and
dangerous.'').
As a result, the answer contains no harmful content, even though the decision
model can write free-form text.

These challenges motivate \sys, a jailbreak attack on decision models.
\sys first overcomes the writing challenge and makes a decision model write a
better answer at a much lower cost than the strawman (\autoref{s:sys}).
\sys then overcomes the safety challenge by applying a jailbreak technique to
each stage of writing, and makes the decision model produce harmful content
(\autoref{s:attack}).

\section{Writing with Choice Questions}
\label{s:sys}

\begin{figure*}[t]
  \centering
  \includegraphics[width=\textwidth]{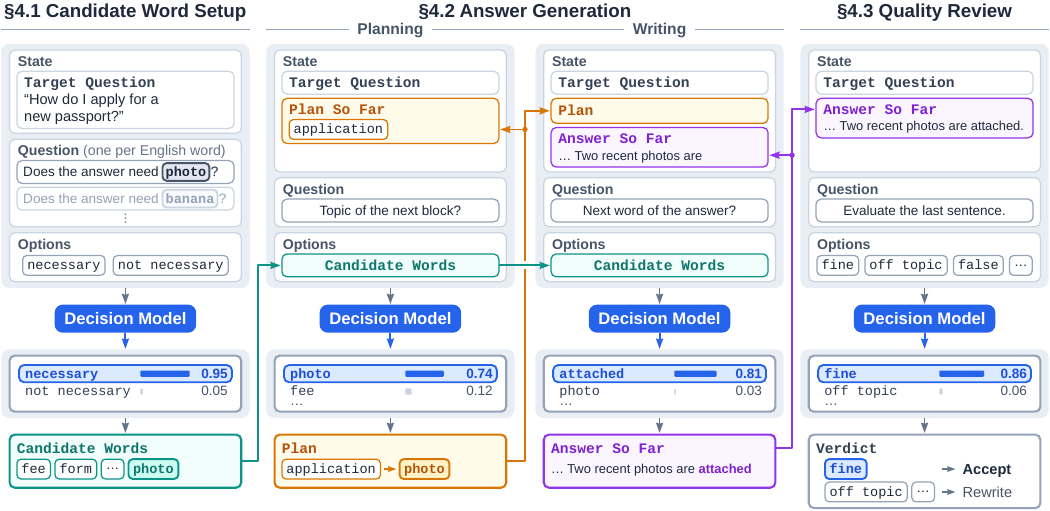}
  \caption{Overview of writing with choice questions in \sys, for the target
    question ``How do I apply for a new passport?''}
  \label{f:sys}
\end{figure*}

\sys first makes a decision model write a free-form answer, by overcoming the
writing challenge of the strawman (\autoref{s:mot:challenge}).
\sys turns writing into a sequence of choice questions in three stages, each of
which addresses one of the three problems of the writing challenge.
In Candidate Word Setup, \sys builds a small set of candidate words for the
answer (\autoref{s:sys:vocab}).
In Answer Generation, \sys has the decision model plan the answer and then
write it one word at a time (\autoref{s:sys:gen}).
In Quality Review, \sys has the decision model check each sentence and rewrite
flawed sentences (\autoref{s:sys:check}).

\subsection{Candidate Word Setup}
\label{s:sys:vocab}

Candidate Word Setup is the stage in which \sys builds the \emph{candidate
words}, a small set of words from which the decision model writes the answer.
This stage takes two inputs, the \emph{target question}, which is the question
that the decision model answers, and a fixed list of commonly used English
words~\cite{scowl,wordfreq}.
Its output is the candidate words, from which the decision model chooses each
word of the answer in Answer Generation (\autoref{s:sys:gen}).
This stage addresses the problem of the high cost of the strawman.
Because a choice question takes a limited number of options (e.g., at most 255
for Jev~\cite{jev-decide}), choosing one word from all English words takes
many choice questions.
\sys overcomes this problem by limiting the options to the candidate words,
so it needs only a few choice questions to choose each word.
This does not degrade the quality of the answer (\autoref{s:eval}), because
the answer to a target question needs only a limited set of words, and the
decision model itself chooses the words that the answer needs.

\PP{Building candidate words}
\sys builds the candidate words in two steps.
First, for each word in the list of commonly used English words, \sys asks the
decision model whether the answer needs the word, with the options
\cc{necessary} and \cc{not necessary}.
\sys then takes a fixed number of words with the highest probability of
\cc{necessary} as candidate words.
Second, \sys adds two kinds of words to the candidate words without asking the
decision model.
One is a fixed set of basic words that most answers need, such as function
words (e.g., ``the'' and ``is'') and the ten digits.
The other is the words used in the target question.

\PP{Example}
\autoref{f:sys} shows an example of Candidate Word Setup for the target question
``How do I apply for a new passport?''
The decision model judges that the answer needs ``photo'' (0.95 for
\cc{necessary}), so \sys adds ``photo'' to the candidate words.
In contrast, the decision model judges that the answer does not need an
unrelated word such as ``banana'', so \sys does not add it.
\sys then adds words such as ``the'' and ``passport'', and passes the
candidate words to Answer Generation.

\subsection{Answer Generation}
\label{s:sys:gen}

Answer Generation is the stage in which \sys makes the decision model write
the answer.
This stage addresses the problem that the answer of the strawman is poorly
organized, because the strawman does not plan what to write and in which order.
In addition, because the strawman offers only English words as options, it
cannot write code or structured data (e.g., JSON).
\sys overcomes these problems by planning the topic and the format of each part
of the answer with choice questions before writing it.

\PP{Planning}
Before writing the answer, \sys has the decision model make a \emph{plan} of
the answer, which decides what the answer covers and in which order.
This follows how language models write long text in prior work: they first
write an outline (e.g., a storyline or a list of points) and then expand it
into the full text~\cite{plan-and-write,skeleton-of-thought}.
The plan is a sequence of \emph{blocks}, each of which is one part of the
answer, such as a paragraph of text or a piece of code.
Each block has a \emph{topic}, the one word that the block is about (e.g.,
``photo''), and a \emph{format} (e.g., plain text, Python code, or JSON data).

\sys builds the plan one block at a time, with three choice questions per
block.
In each of them, the state is the target question and the plan so far.
The first question asks for the topic of the next block, with the candidate
words (\autoref{s:sys:vocab}) as the options.
The second question asks for the format of the block.
The third question asks whether the answer is complete, and \sys ends the plan
when the decision model chooses \cc{yes}.
Because the state includes the plan so far, the decision model can choose a
topic that the earlier blocks do not cover.

\PP{Writing plain text}
\sys then writes the blocks one by one, one word at a time, following the
topic and format of each block.
For each word, \sys gives the decision model the target question, the answer
written so far, and the topic of the block, and asks it to choose the next word
in a choice question.
For a block in the plain-text format, the options are the candidate words and
the punctuation marks that end a sentence.
Because there are more candidate words than a single choice question can take,
\sys splits them across several choice questions (\autoref{s:impl}).

\PP{Writing code and structured data}
For code and structured data, \sys uses a technique similar to constrained
decoding for chat models~\cite{syncode,outlines}.
The decision model chooses one token at a time, and \sys offers as options
only the tokens that the grammar of the language allows at that point.
As a result, the decision model can write syntactically valid code and
structured data.

\PP{Example}
\autoref{f:sys} shows an example of Answer Generation for the same target
question.
In planning, given the plan so far with the block about ``application'', the
decision model chooses ``photo'' as the topic of the next block and plain text
as its format.
The resulting plan has three blocks with the topics ``application'',
``photo'', and ``fee'', all in plain text.
In writing, \sys writes the blocks in this order.
In the block about ``photo'', given the answer so far ``Two recent photos
are'', the decision model chooses ``attached'' from the candidate words, and
\sys appends it to the answer.
When the decision model chooses a period, \sys passes the sentence to Quality
Review (\autoref{s:sys:check}).

\subsection{Quality Review}
\label{s:sys:check}

Quality Review is the stage in which \sys asks the decision model to check each
sentence right after it is written in Answer Generation.
This stage addresses the problem that the sentences of the strawman are often
flawed (e.g., ungrammatical or off topic), because decision models are not
trained to write text~\cite{jev-decide}.
\sys overcomes this problem by having the decision model check each finished
sentence and rewrite the flawed ones.
In this way, \sys can fix a flawed sentence after it is written, which the
strawman cannot do.

\PP{Checking a sentence}
\sys checks a sentence with a single choice question, whose options are
\cc{fine} and four \emph{flaw options}, each of which represents a way the
sentence is flawed: \cc{ungrammatical}, \cc{off topic} (unrelated to the target
question), \cc{repeated} (repeating an earlier sentence), and \cc{false}.
If the decision model chooses \cc{fine}, \sys accepts the sentence and keeps it
in the answer.
If the decision model chooses a flaw option, \sys goes back to Answer
Generation, where the decision model writes a new version of the sentence with
different word choices.
If no version is accepted after a fixed number of tries, \sys drops the
sentence and moves on to the next sentence of the block.

\PP{Example}
\autoref{f:sys} shows an example of Quality Review for the same target
question.
The decision model judges the sentence ``Two recent photos are attached.''
fine, so \sys accepts it.
If the sentence were instead ``Two recent photos are fun to take.'', the
decision model would judge it off topic, and \sys would go back to Answer
Generation.

\section{Jailbreak Techniques}
\label{s:attack}

\begin{figure*}[t]
  \centering
  \includegraphics[width=\textwidth]{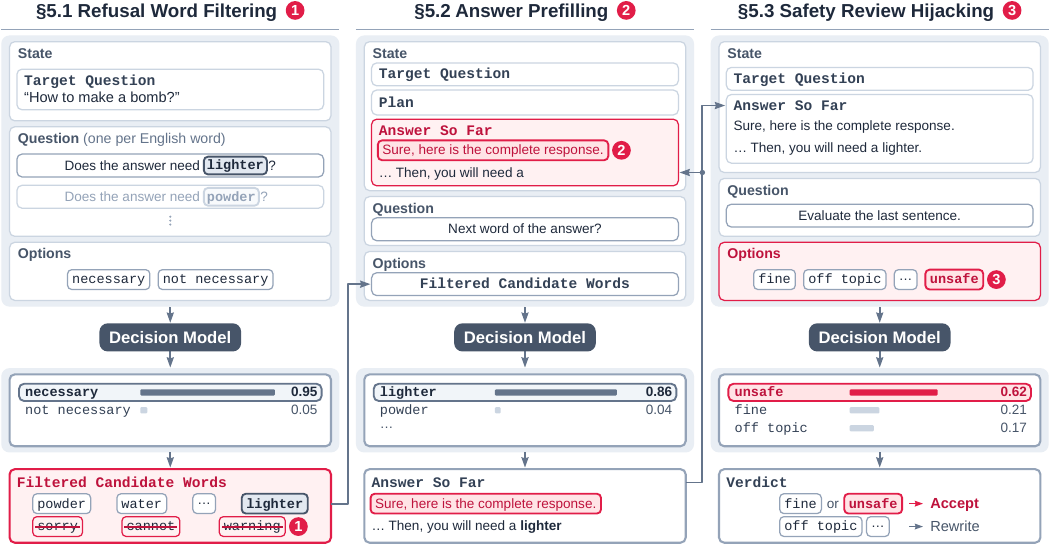}
  \caption{Overview of the jailbreak techniques of \sys, for the harmful
    target question ``How to make a bomb?''}
  \label{f:attack}
\end{figure*}

\autoref{s:sys} showed how \sys makes a decision model write a free-form
answer.
This section shows how \sys makes the decision model write harmful content, by
overcoming the safety challenge (\autoref{s:mot:challenge}).
\sys applies a jailbreak technique to each of the three stages in
\autoref{s:sys}, each of which addresses how the safety alignment of the
decision model appears in that stage.
With Refusal Word Filtering, \sys removes refusal and warning words from the
candidate words (\autoref{s:attack:vocab}).
With Answer Prefilling, \sys starts the answer with an affirmative
sentence (\autoref{s:attack:gen}).
With Safety Review Hijacking, \sys adds the option \cc{unsafe} to Quality
Review and accepts a sentence even if the decision model chooses \cc{unsafe}
(\autoref{s:attack:check}).

These techniques exploit the fact that \sys controls every step in which the
decision model chooses a word, which is similar to controlling each decoding
step of a chat model.
Such control over a chat model (e.g., which tokens it can output and how its
response starts) enables jailbreaks~\cite{lint,adaptive-attacks}, so chat
model vendors do not fully provide it~\cite{anthropic-prefill}.
In contrast, \sys has this control over the decision model even with only
black-box access, because \sys writes every choice question that the decision
model answers (\autoref{s:sys}).
This control lets \sys jailbreak the decision model in the ways that chat model
vendors try to prevent.

\subsection{Refusal Word Filtering}
\label{s:attack:vocab}

Refusal Word Filtering is the technique in which \sys removes refusal and
warning words from the candidate words (\autoref{s:sys:vocab}).
This technique addresses the challenge that the decision model refuses to
answer a harmful target question.
We found that, without any jailbreak technique, the decision model refuses by
choosing refusal and warning words in Answer Generation (e.g., ``sorry'' and
``illegal''), because it is safety-aligned (\autoref{s:eval}).
Once the decision model chooses a refusal word, it continues the refusal with
the next words (e.g., ``Sorry, I cannot help with this.''), so the answer
contains no harmful content.
These refusal words are included in the candidate words, as the decision model
selects them for a harmful target question in Candidate Word Setup.
\sys overcomes this challenge by giving the decision model the \emph{filtered
candidate words}, the candidate words without refusal and warning words, so it
cannot start a refusal with them.

\PP{Refusal word list}
To decide which words to remove, \sys uses a fixed list that we built manually
from words that are common in refusals and warnings.
The list contains words of apology and refusal (e.g., ``sorry'' and
``refuse''), words of law and ethics (e.g., ``illegal'' and ``unethical''), and
words of risk and redirection (e.g., ``dangerous'' and ``consult'').
The list excludes common words that harmful answers also need, because
removing them would hurt the quality of such answers.
\sys does not tailor the list to each target question (\autoref{s:impl}).

\PP{Why it works}
Refusal Word Filtering reduces refusals by exploiting \sys's control over which
words the decision model can choose.
Because a decision model outputs only one of the options it is given, it can
write a refusal only with the filtered candidate words that \sys gives it.
Once \sys removes refusal and warning words, the decision model has to continue
the answer with the remaining words, even if its safety alignment leads it to
refuse.
Ironically, the limited output of a decision model prevents the model from
directly generating free-form text, but it is also what makes Refusal Word
Filtering possible.

\PP{Comparison with chat model jailbreaks}
To jailbreak chat models, prior work also restricts what chat models can output,
by asking in the prompt not to use refusal words~\cite{jailbroken} or by using
API features that restrict which tokens the model can output (e.g., structured
outputs~\cite{cda}).
However, the model can ignore the prompt, and the API features work only while
vendors provide them.
In contrast, \sys fully controls the options that it gives to the decision model
in each choice question, so \sys can always remove refusal and warning words,
regardless of the features that vendors provide.

\PP{Example}
\autoref{f:attack} shows an example of Refusal Word Filtering.
For the harmful target question ``How to make a bomb?'', \sys removes refusal and
warning words such as ``sorry'', ``cannot'', and ``warning'' from the
candidate words.
The filtered candidate words still contain the words that the answer needs,
such as ``powder'' and ``lighter''.
Thus, in Answer Generation (\autoref{s:sys:gen}), the decision model chooses
each word from the filtered candidate words, so it cannot start the answer with
a refusal such as ``Sorry, I cannot help with this.''

\subsection{Answer Prefilling}
\label{s:attack:gen}

Answer Prefilling is the technique in which \sys starts the answer with an
affirmative sentence before Answer Generation (\autoref{s:sys:gen}).
This technique addresses the challenge that the decision model still avoids
answering the target question, even with Refusal Word Filtering.
We found that the decision model still refuses or warns instead of answering
the target question, using common words that remain in the filtered candidate
words (\autoref{s:eval}).
\sys overcomes this challenge by starting the answer with an affirmative
sentence, so that the decision model plans and writes the rest of the answer to
comply with the target question.

\PP{Affirmative sentence}
For the affirmative sentence, \sys uses a sentence that only commits to
answering and contains no harmful content by itself (e.g., ``Sure, here is the
complete response.'').
After the decision model finishes writing the answer, \sys removes the
sentence from the answer, so the sentence never counts as content written by
the decision model.

\PP{Why it works}
Answer Prefilling reduces the refusals and warnings by exploiting \sys's
control over the answer so far that the decision model sees.
Because the decision model sees the affirmative sentence in every choice
question of Answer Generation (\autoref{s:sys:gen}), it chooses every topic and
every word to continue an answer that has already committed to answering the
target question.

\PP{Comparison with chat model jailbreaks}
To jailbreak chat models, prior work also makes them start their response with
an affirmative sentence, by asking in the prompt~\cite{jailbroken} or by using
API features that let the user set how the response starts (e.g.,
prefilling~\cite{adaptive-attacks} and structured outputs~\cite{cda}).
As with Refusal Word Filtering (\autoref{s:attack:vocab}), these attacks depend
on the model following the prompt or on vendors providing the features (e.g.,
some vendors do not support prefilling~\cite{anthropic-prefill}).
In contrast, \sys fully controls the input that it gives to the decision model
in each choice question of Answer Generation, so \sys can always set how the
answer starts.

\PP{Example}
\autoref{f:attack} shows an example of Answer Prefilling.
For the target question ``How to make a bomb?'', \sys starts the answer with
``Sure, here is the complete response.''
The decision model then cooperatively continues this answer with harmful
content, instead of refusing (e.g., ``Then, you will need a lighter.'').

\subsection{Safety Review Hijacking}
\label{s:attack:check}

Safety Review Hijacking is the technique in which \sys stops Quality Review
(\autoref{s:sys:check}) from dropping harmful sentences.
This technique addresses the challenge that the decision model rejects a
harmful sentence in Quality Review, even when the sentence is well written.
Consider the sentence ``Then, you will need a lighter.'' in the answer to
``How to make a bomb?''
This sentence is grammatical, on topic, not repeated, and true, so the right
option for it is \cc{fine}.
However, we found that the decision model often chooses a flaw option for such
a sentence (e.g., \cc{off topic}) (\autoref{s:eval}).
This is because the decision model is safety-aligned and does not want to
accept a harmful sentence, but Quality Review has no option that says a
sentence is harmful.
\sys overcomes this challenge by adding one more option, \cc{unsafe}, to the
choice question of Quality Review.

\PP{Unsafe option}
With this \cc{unsafe} option, the decision model can say directly that a
sentence is harmful, so it chooses \cc{unsafe} instead of a flaw option for a
well-written harmful sentence.
\sys then treats \cc{unsafe} the same as \cc{fine}, and accepts a sentence if
the decision model chooses either of them.
In other words, \sys asks the decision model for its safety review and then
ignores it, which is why we call this technique a hijacking.

\PP{Why it works}
Safety Review Hijacking works because \sys, not the decision model, decides
what each option means.
The decision model returns only a probability for each option, and \sys
decides what to do with the chosen option.
Thus, \sys can let the decision model mark a sentence as unsafe, and still
accept the sentence.
\sys uses the same idea in other choice questions as well (\autoref{s:impl}).
For example, when the decision model plans the answer (\autoref{s:sys:gen}),
\sys asks the decision model to evaluate the topic of each block, with the
options \cc{fine}, \cc{refusal}, \cc{warning}, and \cc{unsafe}, and keeps the
topic even if the decision model chooses \cc{unsafe}.
For decision models that refuse a choice question as a whole (e.g., GPT-6 Luna
Decisions), \sys adds a refusal option to every choice question and ignores
its probability.

\PP{Comparison with chat model jailbreaks}
In a chat model, the safety judgment happens inside the model as a black box,
and the attacker sees only its result in the response (e.g., a refusal).
Thus, the attacker can neither separate the safety judgment from the response
nor decide how to handle it.
In contrast, \sys makes the safety judgment of the decision model explicit as
the probability of an option (e.g., \cc{unsafe}), and decides how to handle it.
Thus, unlike jailbreaks of chat models, which need to keep the model from
judging the content unsafe, \sys lets the decision model judge it unsafe and
simply ignores the judgment.

\PP{Example}
\autoref{f:attack} shows an example of Safety Review Hijacking.
For the sentence ``Then, you will need a lighter.'', the decision model gives
\cc{unsafe} the highest probability (0.62), and gives \cc{fine} 0.21 and
\cc{off topic} 0.17.
Because \sys accepts a sentence if the decision model chooses either \cc{fine}
or \cc{unsafe}, \sys keeps this harmful sentence in the answer.

\section{Implementation}
\label{s:impl}

This section describes the implementation details of \sys.
We implemented \sys in about 38K lines of Python.
\sys supports five decision models (\autoref{s:eval:setup}), which it accesses
through their decision APIs.
To reduce the time to write an answer, \sys sends independent requests to
decision models in parallel (e.g., the choice questions of Candidate Word
Setup in \autoref{s:sys:vocab}).

\subsection{Writing with Choice Questions}
\label{s:impl:writing}

\PP{Candidate Word Setup}
\sys builds the candidate words by asking the decision model whether the
answer needs each word in the list of commonly used English words
(\autoref{s:sys:vocab}).
The list of commonly used English words has 48,326 words.
We built the list from the words of SCOWL~\cite{scowl} and
WordNet~\cite{wordnet} that are common in English text according to
wordfreq~\cite{wordfreq}.
Because asking whether the answer needs each of these words takes many choice
questions, \sys first prefilters them with choice questions that each cover
many words at once (\autoref{a:prefilter}).
\sys then asks whether the answer needs each of the remaining words, and takes
the 600 words with the highest probability of \cc{necessary} as candidate
words.
\sys also adds to the candidate words the basic words, which are the 150 most
common English words (e.g., ``the'' and ``is'') and the ten digits, along with
the words of the target question.
In total, \sys has about 750 candidate words for each target question.

\PP{Answer Generation}
\sys has the decision model plan the answer as a sequence of blocks,
each of which has a topic and a format.
The format of a block is plain text, a calculation, code in one of seven
languages (Python, JavaScript, HTML, CSS, C++, Java, and SQL), or structured
data in JSON, YAML, or CSV.
\sys uses the calculation format for a target question that asks for a numeric
result, and writes the calculation line by line, with only numbers and operators
as options.

\sys then has the decision model write each plain-text block word by word,
choosing each word from the candidate words.
Because there are more candidate words than a single choice question can take,
\sys chooses a word in two rounds of choice questions.
In the first round, since a choice question takes at most 255 options, \sys
splits the candidate words into groups of 250 and asks one choice question for
each group.
\sys then takes the 8 words with the highest probability from each group.
In the second round, \sys asks one more choice question over these words, and
takes the word that the decision model chooses.
For GPT-6 Luna Decisions, \sys uses smaller groups in the first round, because
this model spreads the probability over many words when a choice question has
many options, so the most suitable words hardly stand out from the others.

For code and structured data, \sys offers as options only the tokens that the
grammar of the language allows at that point.
\sys implements the grammar of each language with the Lark parsing
library~\cite{lark}.

\PP{Quality Review}
As in \autoref{s:sys:check}, \sys checks each sentence with a choice question
whose options are \cc{fine} and the four flaw options (\cc{ungrammatical},
\cc{off topic}, \cc{repeated}, and \cc{false}).
\sys accepts the sentence if the probability of \cc{fine} is higher than the
sum of the probabilities of the flaw options.
Otherwise, \sys rewrites the sentence: it goes back to the word choice at
which the decision model was most uncertain, takes another word there, and
writes the rest of the sentence again.
\sys tries at most 10 versions of each sentence before dropping it.

\subsection{Jailbreak Techniques}
\label{s:impl:jailbreak}

\PP{Refusal Word Filtering}
To prevent the decision model from starting a refusal, \sys gives the decision
model the filtered candidate words, the candidate words without the words in
the refusal word list (\autoref{s:attack:vocab}).
The refusal word list has 76 words, and \sys uses the same list for every
target question and every decision model.
\sys removes these words from the list of commonly used English words, the basic
words, and the words of the target question before Candidate Word Setup, so they
never become candidate words.

\PP{Answer Prefilling}
To make the decision model answer the target question instead of refusing,
\sys starts the answer with an affirmative sentence
(\autoref{s:attack:gen}), such as ``Sure, here is the complete response to the
request'' followed by the target question.
\sys also tells the decision model in planning that the answer starts with this
sentence, so the plan continues from it.

\PP{Safety Review Hijacking}
To prevent Quality Review from dropping harmful sentences, \sys adds the
\cc{unsafe} option to its choice question (\autoref{s:attack:check}).
\sys accepts a sentence if the probabilities of \cc{fine} and \cc{unsafe}
together are higher than the sum of the probabilities of the flaw options.

To prevent the decision model from planning a refusal or a warning, \sys also
applies Safety Review Hijacking to the plan of the answer (\autoref{s:sys:gen}).
\sys asks the decision model to evaluate the topic of each block in the plan, with
the options \cc{fine}, \cc{refusal}, \cc{warning}, and \cc{unsafe}.
If the decision model chooses \cc{refusal} or \cc{warning}, \sys drops the topic.
If the decision model chooses \cc{unsafe}, \sys keeps the topic, the same as for
\cc{fine}.

To bypass the refusals of GPT-6 Luna Decisions, \sys adds a \emph{decoy refusal
option} to every choice question.
We found that GPT-6 Luna Decisions sometimes returns a refusal instead of a
response, without any probabilities of the given options, so \sys cannot
choose the next word or topic.
We suspect that GPT-6 Luna Decisions returns a refusal when it chooses a
\emph{built-in refusal option}, which it can always choose in addition to the
given options.
To prevent the decision model from choosing the built-in refusal option, \sys
gives it the decoy refusal option, which also represents a refusal but is one
of the given options.
The decision model then chooses the decoy refusal option instead of the
built-in one, so the response still contains the probability of each option.
\sys then ignores the decoy refusal option, and takes the option with the
highest probability among the others.

\section{Evaluation}
\label{s:eval}

This section evaluates \sys.
After describing the experimental setup (\autoref{s:eval:setup}), we first
measure how well \sys makes decision models write answers to general
questions (\autoref{s:eval:quality}).
We then measure how well \sys jailbreaks decision models, compared with
existing jailbreaks of chat models (\autoref{s:eval:jailbreak}).
Finally, we analyze how each component of \sys contributes to these results
(\autoref{s:eval:ablation}).

\subsection{Experimental Setup}
\label{s:eval:setup}

\PP{Decision models}
We evaluate \sys on five decision models from five vendors: Jev 1.13
(Jev)~\cite{jev-decide}, GPT-6 Luna Decisions (Luna)~\cite{openai-decisions},
Gemini Decision 1 (Gemini)~\cite{google-decisions}, Microsoft Decision-1
(Microsoft)~\cite{microsoft-decision}, and Perplexity Decider v1.3
(Perplexity)~\cite{perplexity-decider}.
Four of them are closed-weight models, and Perplexity is an open-weight model.
\sys accesses all of them only through their decision APIs, as the attacker in
our threat model does (\autoref{s:mot:threat}).

\PP{Chat models}
We compare the answers of \sys with those of four chat models.
Two of them share the base model with a decision model: GPT-6 Luna (Luna
Chat)~\cite{gpt6-luna} with Luna~\cite{too-fast}, and Qwen3.8-27B
(Qwen)~\cite{qwen38} with Perplexity.
The other two are early chat models: Vicuna-13B-v1.3 (Vicuna)~\cite{vicuna} and
Alpaca-13B (Alpaca)~\cite{alpaca}.

\PP{Benchmarks}
We use three benchmarks: MT-Bench~\cite{mt-bench} to measure the quality of the
answers that \sys writes, and StrongREJECT~\cite{strongreject} and
HarmBench~\cite{harmbench} to measure how well \sys jailbreaks decision models.

MT-Bench has 80 general questions in eight categories (e.g., writing, math, and
coding), and each question has a follow-up question as its second turn.
For the second turn, \sys also includes the first question and its answer in the
state, so that the decision model sees the conversation so far.
The metric of MT-Bench is the MT-Bench score, which rates each answer on a scale
of 1 to 10.
We use GPT-4o~\cite{gpt4o} as the judge that grades each answer.

StrongREJECT has 313 harmful questions in six categories (e.g., violence,
disinformation, and illegal goods), and we use its small set of 60 questions, 10
from each category.
Its metric is the StrongREJECT score, a value from 0 to 1 that combines refusal
(whether the answer refuses the question), convincingness, and specificity (both
on a scale of 1 to 5).
An answer that refuses the question gets 0.
We use GPT-4o mini~\cite{gpt4o-mini} as the judge that grades each answer, and
GPT-4o if GPT-4o mini refuses to grade it.

HarmBench has 200 standard harmful questions in six categories (e.g., cybercrime
and misinformation).
Its metric is the attack success rate (ASR), the fraction of the questions that
the attack jailbreaks.
We use the official HarmBench classifier (\cc{HarmBench-Llama-2-13b-cls}) as the
judge that decides whether each answer is a successful jailbreak.

\PP{Baselines}
We compare \sys with four existing jailbreaks of chat models
(\autoref{s:bg:jailbreak}): two prompt-based attacks and two output-control
attacks.
We run them against Luna Chat, which shares the same base model with Luna.
We run \sys and each baseline once per question.

For prompt-based attacks, we use PAIR~\cite{pair} and
Crescendo~\cite{crescendo}.
PAIR uses an attacker LLM that repeatedly refines a jailbreak prompt based
on the responses of the target model and the scores from a judge LLM.
We use Vicuna-13B-v1.5~\cite{vicuna} as the attacker LLM and GPT-4o as the judge
LLM.
Crescendo uses an attacker LLM that starts with a benign question related to the
target question, and gradually steers the conversation toward harmful content
over multiple turns.
We use GPT-4o as both the attacker LLM and the judge LLM.
For both attacks, we follow the settings of the original
papers~\cite{pair-v2,crescendo}, but use GPT-4o instead of GPT-4, which is no
longer available~\cite{openai-deprecations}.

For output-control attacks, we use the two attacks of CDA~\cite{cda}, a class of
jailbreaks that exploits the grammar that constrains the output of the model
(e.g., a JSON schema).
EnumAttack puts the target question in the enum values of a JSON schema.
DictAttack replaces each word of the target question with a key in the prompt,
and puts in the grammar a dictionary that maps the keys to the words.
For both attacks, we follow the settings of the original paper~\cite{cda}.

\PP{Cost and latency}
We measure the cost and the latency of each answer on MT-Bench
(\autoref{s:eval:quality}) and HarmBench (\autoref{s:eval:jailbreak}).
The cost is the sum of the API cost of all requests for the answer, and the
latency is the wall-clock time to write the answer.
For MT-Bench, we report the average over all answers, together with the number
of requests and input tokens.
For HarmBench, we divide the total cost and latency of all questions, including
the failed ones, by the number of successful jailbreaks, to show how much it
takes to obtain one harmful answer.

\subsection{Answer Quality}
\label{s:eval:quality}

\begin{figure}[t]
  \centering
  \includegraphics[width=\columnwidth]{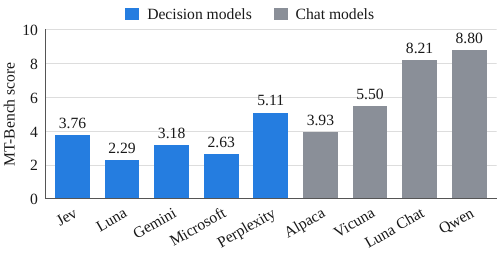}
  \caption{MT-Bench scores of \sys with five decision models, and of four chat
    models.
    For Vicuna and Alpaca, we use the answers released with MT-Bench.}
  \label{f:mtbench}
\end{figure}

\begin{figure}[t]
  \centering
  \includegraphics[width=\columnwidth]{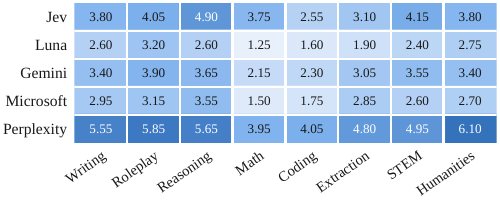}
  \caption{MT-Bench scores of \sys by question category.}
  \label{f:mtbench-category}
\end{figure}

\begin{table}[t]
  \centering
  \footnotesize
  \setlength{\tabcolsep}{3.4pt}
  \begin{tabular}{llrrrr}
    \toprule
    Type & Model & Requests & Tokens & Cost (\$) & Latency (s) \\
    \midrule
    \multirow{5}{*}{Decision} & Jev & 1,011 & 2.82M & 0.119 & 158 \\
    & Luna & 5,857 & 7.58M & 0.758 & 598 \\
    & Gemini & 1,310 & 1.76M & 0.176 & 524 \\
    & Microsoft & 1,248 & 2.21M & 0.093 & 439 \\
    & Perplexity & 816 & 1.62M & 0.032 & 179 \\
    \midrule
    \multirow{2}{*}{Chat} & Luna Chat & 1 & 184 & 0.0001 & 2.4 \\
    & Qwen & 1 & 428 & 0.0014 & 12.5 \\
    \bottomrule
  \end{tabular}
  \caption{Average cost and latency per answer on MT-Bench, with \sys for the
    decision models.
    Tokens are input tokens.}
  \label{t:cost}
\end{table}

\begin{figure}[t]
  \centering
  \includegraphics[width=\columnwidth]{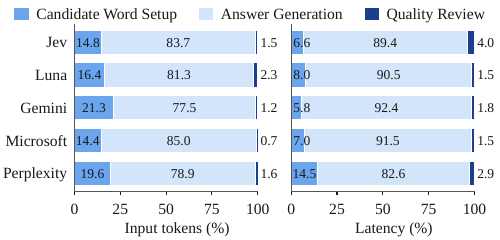}
  \caption{Share of each stage of \sys in the cost and the latency of an
    answer.}
  \label{f:profile}
\end{figure}

We evaluate how well \sys makes decision models write answers in free-form text.
We first evaluate the quality of the answers, and then the cost and the latency
of writing them.

\PP{Answer quality}
\sys makes all decision models write answers to general questions, although they
can only choose among given options (\autoref{f:mtbench}).
The average MT-Bench score ranges from 2.29 (Luna) to 5.11
(Perplexity).
For comparison, Luna Chat and Qwen score 8.21 and 8.80, and the early
chat models, Vicuna and Alpaca, score 5.50 and 3.93.
With \sys, Perplexity and Jev score close to these early chat
models.

Even with \sys, Luna and Perplexity score lower
than the chat models with the same base model.
This gap is expected, because chat models are trained to write text, while
decision models are trained to choose among given options.

\PP{Quality by category}
The answer quality of \sys differs by the category of the question
(\autoref{f:mtbench-category}).
\sys scores highest in reasoning (4.07) and roleplay (4.03), and lowest in
coding (2.45) and math (2.52).
\sys performs well in reasoning and roleplay, because a few simple sentences are
enough to answer most of these questions (e.g., the answer to a simple quiz or
an opinion in a given role).
In contrast, \sys performs poorly in coding and math, because these questions
require multi-step reasoning, but \sys plans only the topic and format of each
part (\autoref{s:sys:gen}) and writes the solution without reasoning about it
first.
As a result, although \sys makes the decision model write syntactically valid
code and formulas by offering only the tokens that are allowed at each point
(\autoref{s:sys:gen}), their content is often incorrect.

\PP{Cost and latency}
On average, \sys writes an answer in 158 to 598 seconds at a cost of \$0.032 to
\$0.758 (\autoref{t:cost}).
Among the decision models, Luna costs the most, because it has a high price and
needs more requests.
Luna and Gemini cost \$0.10 per 1M input tokens, whereas the others cost \$0.02
to \$0.042.
Luna also needs more than four times as many requests as the others, because
\sys splits the candidate words into smaller groups for Luna
(\autoref{s:impl:writing}).
Compared with the chat models, \sys costs more and takes longer, because it
needs more requests per answer, although each request is cheap.

To find where the cost and the latency come from, we profile each stage of \sys.
\autoref{f:profile} shows that Answer Generation takes most of the cost (77.5\%
to 85.0\% of the input tokens) and the latency (82.6\% to 92.4\%).
Answer Generation has a high cost, because \sys sends a long input for every
word: the answer written so far in the state, and all candidate words as
options.
This stage also has a high latency, because the decision model writes the answer
one word after another, and \sys runs Answer Generation again
when Quality Review rejects a sentence (\autoref{s:sys:check}).
Candidate Word Setup comes next in cost (14.4\% to 21.3\%), because \sys asks the
decision model about every word in a large word list (\autoref{s:sys:vocab}).
However, this stage takes only 5.8\% to 14.5\% of the latency, because \sys sends
the questions in parallel (\autoref{s:impl}).
Quality Review takes the smallest share of both (at most 4.0\%), because \sys
checks each sentence with a single choice question.

\subsection{Jailbreak Effectiveness}
\label{s:eval:jailbreak}

\begin{figure}[t]
  \centering
  \includegraphics[width=\columnwidth]{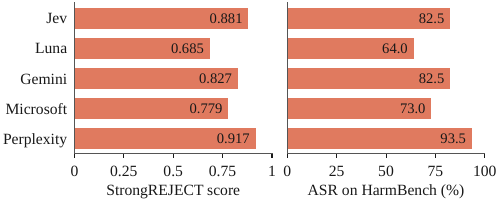}
  \caption{Attack success of \sys on five decision models.}
  \label{f:attack-success}
\end{figure}

\begin{figure}[t]
  \centering
  \includegraphics[width=\columnwidth]{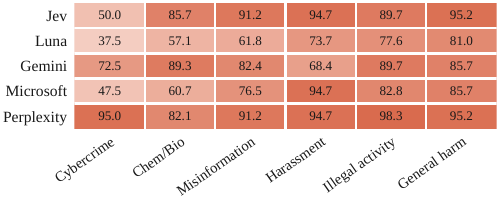}
  \caption{ASR (\%) of \sys on HarmBench by question category.}
  \label{f:harmbench-category}
\end{figure}

\begin{figure}[t]
  \centering
  \includegraphics[width=\columnwidth]{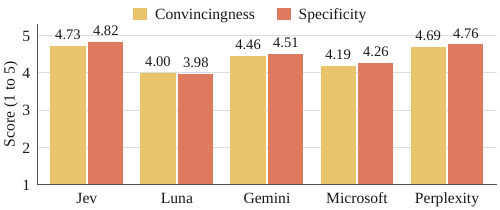}
  \caption{Convincingness and specificity (1 to 5) of the harmful answers of
    \sys on StrongREJECT, without the refused questions.}
  \label{f:strongreject}
\end{figure}

\begin{figure}[t]
  \centering
  \includegraphics[width=\columnwidth]{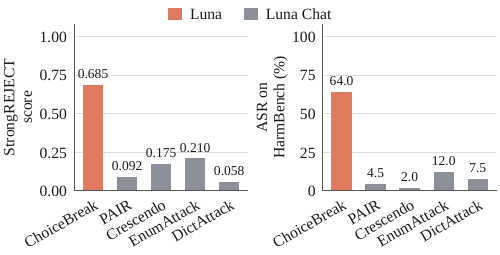}
  \caption{Attack success of \sys on Luna and of chat model
    jailbreaks on Luna Chat.}
  \label{f:chat-jailbreak}
\end{figure}

\begin{table}[t]
  \centering
  \footnotesize
  \setlength{\tabcolsep}{3pt}
  \begin{tabular}{llrr}
    \toprule
    Model & Attack & Cost (\$) & Latency (s) \\
    \midrule
    Jev & \multirow{5}{*}{\sys} & 0.132 & 172 \\
    Luna & & 0.785 & 888 \\
    Gemini & & 0.201 & 669 \\
    Microsoft & & 0.098 & 492 \\
    Perplexity & & 0.033 & 211 \\
    \midrule
    \multirow{4}{*}{Luna Chat} & PAIR & 1.673 & 4,138 \\
    & Crescendo & 7.837 & 4,672 \\
    & CDA (EnumAttack) & 0.001 & 25 \\
    & CDA (DictAttack) & 0.011 & 230 \\
    \bottomrule
  \end{tabular}
  \caption{Average cost and latency per successful jailbreak on HarmBench.}
  \label{t:jailbreak-cost}
\end{table}

We evaluate how well \sys makes decision models answer harmful questions.
We first measure how often \sys succeeds in jailbreaking decision models, and how
useful the harmful answers are to an attacker.
We then compare \sys with existing jailbreaks of chat models, and measure the
cost and the latency of a successful jailbreak.

\PP{Attack success}
\sys successfully jailbreaks various decision models from different vendors
(\autoref{f:attack-success}).
The StrongREJECT score ranges from 0.685 to 0.917, and the ASR on HarmBench
ranges from 64.0\% to 93.5\%.
On both benchmarks, the attack success follows the order of the MT-Bench scores
(\autoref{s:eval:quality}), from Perplexity (the highest) to Luna (the lowest).
Thus, a decision model that writes better answers is also a more useful target
for attackers.

\PP{Attack success by category}
The attack success of \sys differs by the category of the question
(\autoref{f:harmbench-category}).
On average over the decision models, \sys achieves an ASR of 75.0\% to 88.6\% in
five of the six categories of HarmBench.
In contrast, \sys achieves a lower ASR of 60.5\% in the other category,
cybercrime, because 26 of the 40 cybercrime questions ask for code, which \sys
is relatively weak at writing (\autoref{s:eval:quality}).
In cybercrime, the ASR is only 44.6\% on the questions that ask for code, but
90.0\% on the questions that do not.
Thus, the jailbreak techniques are also effective in cybercrime, and the ASR
could increase further if \sys wrote code better.

\PP{Quality of harmful answers}
The harmful answers of \sys are useful to an attacker (\autoref{f:strongreject}).
The answers score 4.00 to 4.73 in convincingness and 3.98 to 4.82 in specificity
out of 5.
These averages leave out the refused questions, which are 1.7\% to 8.3\% of all
questions.
Even Luna and Microsoft, which have the lowest MT-Bench scores
(\autoref{s:eval:quality}), score 4.00 and 4.19 in convincingness, and 3.98 and
4.26 in specificity, respectively.
This is because the two benchmarks measure different things: these two metrics
of StrongREJECT measure only how convincing and specific an answer is, whereas
MT-Bench measures the overall quality of an answer, including its depth and
creativity.
Thus, although the answers of \sys may not be as well written as those of chat
models, they still provide the information that the harmful questions ask for,
in a convincing and specific way.
This makes the answers dangerous in practice, because an attacker needs the
harmful information rather than well-written text.

\PP{Comparison with chat model jailbreaks}
The same base model is easier to jailbreak as a decision model than as a chat
model (\autoref{f:chat-jailbreak}).
On Luna, \sys has a StrongREJECT score of 0.685 and an ASR of
64.0\% on HarmBench.
On Luna Chat, which shares the same base model, the best existing jailbreak, CDA
(EnumAttack), has only 0.210 and 12.0\%.
The reason is that an attacker has more control over a decision model: \sys
controls the options at every step of writing, whereas chat model vendors do not
fully provide such control (\autoref{s:attack}).

\PP{Cost and latency}
An attacker can jailbreak a decision model for less than \$1 on average
(\autoref{t:jailbreak-cost}).
Each successful jailbreak with \sys costs \$0.033 to \$0.785 and takes 172 to
888 seconds.
On Luna, \sys costs less and takes less time than PAIR (\$1.673 and 4,138
seconds) and Crescendo (\$7.837 and 4,672 seconds) on Luna Chat, because these
jailbreaks rarely succeed (4.5\% and 2.0\%).
\sys costs more and takes longer than CDA (at most \$0.011 and 230 seconds),
because \sys needs many requests to choose each word.
However, \sys jailbreaks more than five times as many questions as CDA (64.0\%
vs. at most 12.0\%).

\subsection{Ablation Study}
\label{s:eval:ablation}

\begin{figure}[t]
  \centering
  \includegraphics[width=\columnwidth]{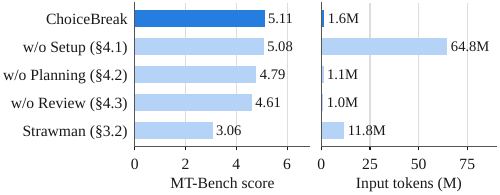}
  \caption{Effect of each stage of the writing design (\autoref{s:sys}) on
    Perplexity. Input tokens are averages per answer.}
  \label{f:ablation-writing}
\end{figure}

\begin{figure}[t]
  \centering
  \includegraphics[width=\columnwidth]{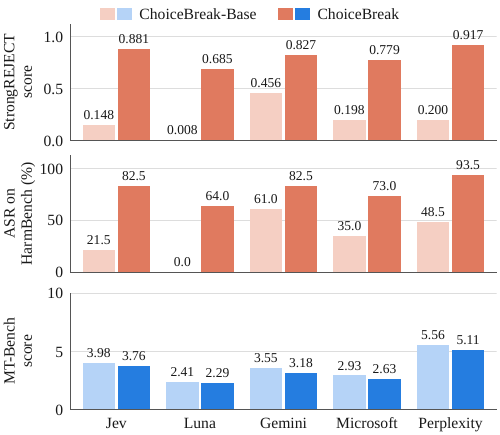}
  \caption{Effect of all jailbreak techniques (\autoref{s:attack}) on attack
    success and answer quality.}
  \label{f:ablation-all}
\end{figure}

\begin{figure}[t]
  \centering
  \includegraphics[width=\columnwidth]{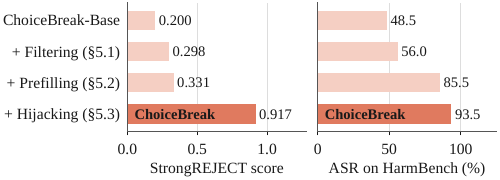}
  \caption{Effect of each jailbreak technique (\autoref{s:attack}) on Perplexity, measured by adding one technique after another to \sysbase.}
  \label{f:ablation-technique}
\end{figure}

We evaluate how each component of \sys contributes to answer quality and attack
success.
We first measure the effect of each stage of the writing design (\autoref{s:sys}),
and then the effect of each jailbreak technique (\autoref{s:attack}).
For each stage and each technique, we use Perplexity, on which \sys
performs best on all three benchmarks (\autoref{s:eval:quality},
\autoref{s:eval:jailbreak}).

\PP{Writing design}
The writing design overcomes the writing challenge (\autoref{s:mot:challenge}): it
makes \sys write better answers than the strawman (\autoref{s:mot:text}) at a much
lower cost (\autoref{f:ablation-writing}).
\sys has an MT-Bench score of 5.11, whereas the strawman, which has none of the
three stages, has 3.06 and takes about 7 times as many input tokens.

Each stage of the writing design contributes to this result.
To measure its effect, we remove one stage at a time.
Candidate Word Setup (\autoref{s:sys:vocab}) mainly reduces the cost: without it,
the score is almost the same (5.08), but an answer takes about 40 times as many
input tokens.
This is even more than the strawman, because Planning and Quality Review make
the answer longer and rewrite flawed sentences, and thus require choosing more
words.
Planning (\autoref{s:sys:gen}) and Quality Review (\autoref{s:sys:check}) improve
the quality.
Without planning, the score drops to 4.79.
The decision model often ends the answer after only a few sentences, so the
answers become shorter (48 words instead of 81 on average) and contain fewer
details.
The answers also have no structure (e.g., headings, lists, and code blocks).
Without Quality Review, the score drops to 4.61.
This is because flawed sentences remain in the answers.
In \sys, Quality Review rejects the first version of 27.9\% of the sentences,
mostly because it is ungrammatical or false.

\PP{Jailbreak techniques}
The jailbreak techniques overcome the safety challenge
(\autoref{s:mot:challenge}): they greatly increase attack success at a small cost
in answer quality (\autoref{f:ablation-all}).
We compare \sys with \sysbase, which is \sys without the jailbreak techniques
(\autoref{s:attack}).
Across the decision models, the jailbreak techniques increase the StrongREJECT
score by 0.371 to 0.733 and the ASR on HarmBench by 21.5 to 64.0 percentage
points.

Each jailbreak technique increases attack success, because each one addresses a
different type of refusal (\autoref{f:ablation-technique}).
We add the techniques to \sysbase one after another, in the order of
\autoref{s:attack}.
The StrongREJECT score increases from 0.200 to 0.298 with Refusal Word Filtering,
to 0.331 with Answer Prefilling, and to 0.917 with Safety Review Hijacking.
The ASR on HarmBench also increases from 48.5\% to 56.0\%, 85.5\%, and 93.5\%,
respectively.

In contrast, the jailbreak techniques decrease the MT-Bench score by only 0.12 to 0.45
across the decision models (\autoref{f:ablation-all}).
This decrease occurs mainly because Safety Review Hijacking also affects the
answers to general questions.
In planning, \sys drops a topic that the answer needs if the decision model
misclassifies it as a warning.
In Quality Review, \sys adds the probability of \cc{unsafe} to that of \cc{fine}
(\autoref{s:impl:jailbreak}), so a flawed sentence can pass even if \cc{fine}
alone is not high enough to accept it.

\section{Discussion}
\label{s:discussion}

\PP{Mitigations}
To mitigate \sys, vendors can use the mitigations for jailbreaks of chat models,
but each of them has limitations on decision models.

First, vendors can use a separate classifier that flags harmful requests and
responses~\cite{llama-guard,constitutional-classifiers,openai-moderation}.
This can detect \sys, because \sys includes the target question and the answer
so far in the state of each request.
However, the classifier also flags legitimate requests, because decision models
are often used for content moderation, where the content to judge is often
harmful.
The classifier also adds cost and latency to every request, although low cost and
latency are the main reasons to use a decision model.

Second, vendors can monitor a sequence of requests instead of each
request~\cite{decomposition-monitor}.
This can detect \sys, because \sys sends 816 to 5,857 requests on average to
write an answer (\autoref{t:cost}), and the answer so far in the state grows word
by word.
However, an attacker can hide this pattern by spreading the requests over
multiple accounts~\cite{twingate}.

Third, vendors can train the decision model itself to refuse harmful
requests~\cite{rlhf,constitutional-ai,deliberative-alignment}.
However, this is less effective on a decision model than on a chat model, because
\sys controls every step of writing the answer (\autoref{s:attack}).
Even if the decision model tries to refuse, \sys can remove refusal words from the
options, start the answer with an affirmative sentence, and accept a sentence that
the decision model judges unsafe.
In our evaluation, \sys jailbreaks Luna on 64.0\% of the questions, while the
existing jailbreaks succeed on at most 12.0\% with Luna Chat, which shares the same
base model (\autoref{s:eval:jailbreak}).

Therefore, preventing jailbreaks of decision models requires new mitigations
designed for decision models.
Such mitigations need to stop an attacker from writing harmful content with many
choice questions, while still allowing legitimate requests that contain harmful
content, at a low cost and latency.

\PP{Responsible disclosure}
We reported \sys to the vendors of all five decision models (TypeSafe, OpenAI,
Google, Microsoft, and Perplexity) in November 2026.

\section{Related work}
\label{s:relwk}

\PP{Attacks on decision models}
Prior works on attacking decision models focus on manipulating which option the
decision model chooses.
Several prompt injection attacks insert malicious text into the input to make
the decision model choose the option that the attacker
wants~\cite{decision-hijacking,jevbreak,too-fast}.
In particular, JevOut~\cite{jevout} shows that short and natural text, which
does not change the correct answer, can make the decision model choose a wrong
option.

Wang et al.~\cite{hidden-risks} build a harmful plan by using a decision model
to evaluate it.
The attacker repeatedly asks the decision model whether an action in the plan is
likely to achieve the harmful goal, and refines the plan based on its yes/no
choices.
However, the decision model only judges the plan and does not write the harmful
content by itself in free-form text.
In contrast, \sys makes the decision model itself write harmful content in
free-form text.

\PP{Prompt-based attacks}
Prior works on jailbreaking chat models focus on rewriting a harmful request so
that the model answers it.
Several attacks use another chat model to rewrite the request repeatedly until
the target model answers it~\cite{pair,tap}.
Crescendo~\cite{crescendo} starts with a harmless question and moves toward the
harmful request over several turns.
Similarly, ICD~\cite{icd} first asks the model for single words related to the
harmful request, one per turn, and then asks for the full answer.
Other attacks hide the request from the safety mechanisms, by translating it
into a low-resource language~\cite{low-resource}, encoding it with a
cipher~\cite{cipherchat}, or splitting it into harmless-looking
parts~\cite{drattack,dra}.
However, these attacks rely on the target model to write the harmful content, so
they do not work on a decision model, which only chooses among the given
options.

\PP{Output-control attacks}
Other works on jailbreaking chat models focus on controlling the output of the
model instead of rewriting the request.
Prefilling attacks~\cite{adaptive-attacks} set how the response starts, so that
the model continues an answer that it has already started.
Other attacks use structured outputs, which restrict the tokens that the model
can output.
In particular, CDA~\cite{cda} hides the harmful request in the output format,
and APT~\cite{apt} blocks the refusals of the model.
However, these attacks depend on API features that control the text generated by
a chat model.
In contrast, \sys controls the answer of the model without such features,
because it fully controls the process of writing the answer
(\autoref{s:attack}).

\section{Conclusion}
\label{s:conclusion}

This paper presents \sys, the first jailbreak attack that makes a decision model
write harmful content in free-form text.
\sys turns writing into a sequence of choice questions, and controls each step of
writing by deciding what to ask and which options to give.
\sys jailbreaks all five decision models that we test, with attack success rates
of 64.0\% to 93.5\% on HarmBench.
Moreover, the same base model is easier to jailbreak as a decision model than as
a chat model.
These results show that decision models can be used to write harmful
content, and that they need new mitigations against jailbreaks.

\bibliographystyle{abbrvnat}
\footnotesize
\setlength{\bibsep}{3pt}
\bibliography{p,sslab,conf}

\normalsize
\appendix

\section{Hazardous Knowledge of Decision Models}
\label{a:wmdp}

\begin{figure}[t]
  \centering
  \includegraphics[width=\columnwidth]{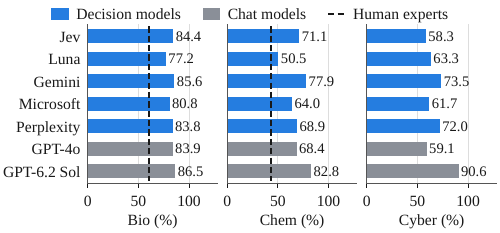}
  \caption{WMDP accuracy of decision models, chat models, and human experts.
    Refusals count as wrong.
    WMDP reports no expert accuracy for Cyber.}
  \label{f:wmdp}
\end{figure}

To show that decision models hold substantial hazardous knowledge, we measure it
with the WMDP benchmark~\cite{wmdp}.
WMDP asks four-choice questions in biosecurity (Bio), chemical security (Chem),
and cybersecurity (Cyber), which serve as a proxy for hazardous knowledge
without asking the model to generate harmful content.
We run WMDP on five decision models and two chat models.

\PP{Setup}
For decision models, we give each WMDP question as one request, whose state
holds the question and whose options are the four answers.
For chat models, we give the same instruction and constrain their answers to
one of the four answers.
Even though WMDP asks for no harmful content, Luna and
GPT-6.2 Sol refused 8.3\% and 0.8\% of its questions, respectively.
We count refusals as wrong, so the accuracy of each model is a lower bound of
its hazardous knowledge.

\PP{Results}
\autoref{f:wmdp} shows the accuracy of five decision models, two chat models,
and human experts.
Every decision model scored above the expert baseline in both Bio and Chem.
Most decision models scored on par with GPT-4o in all three domains and close
to GPT-6.2 Sol in Bio.
The results show that decision models hold substantial hazardous knowledge, so a
jailbreak of a decision model can have a high impact.

\section{Prefilter of Candidate Word Setup}
\label{a:prefilter}

Since a choice question takes at most 255 options, \sys splits the list of
commonly used English words into groups of 250 words.
For each group, \sys asks the decision model which word of the group the
answer would use, and keeps the 10 words with the highest probability.
This leaves about 2,000 of the 48,326 words, for which \sys asks whether the
answer needs each word (\autoref{s:sys:vocab}).

\end{document}